\documentclass[runningheads]{llncs}
\usepackage[T1]{fontenc}
\usepackage{graphicx}
\usepackage{tikz}
\usetikzlibrary{positioning,fit,backgrounds,arrows.meta}
\usepackage{circuitikz}
\usepackage{amsmath}
\usepackage{amsfonts}
\usepackage{comment}
\begin{document}
\title{Safexten: Generating Zero-Knowledge Proofs for Browser Extension Safety}


\author{Diya Krishnan\inst{1}\orcidID{0000-1111-2222-3333} \and
Sarah Scheffler\inst{1}\orcidID{1111-2222-3333-4444} }

\authorrunning{D. Krishnan and S. Scheffler}

\institute{Carnegie Mellon University, Pittsburgh, Pennsylvania, US\\
\email{\{diyak,sscheffl\}@andrew.cmu.edu}}

\maketitle              

\begin{abstract}
Current methods for ensuring that browser extensions adhere to security and privacy policies primarily rely on the trust in the hosting software store such as Google's Chrome Store or Firefox's add-on site. However, programmers have been able to repeatedly evade the hybrid methods of automated and manual quality control. This allows malicious actors to distribute browser extensions that spy on and exfiltrate sensitive and private user data.
We introduce Safexten, a novel extension analysis tool based on zero-knowledge proofs that provides a cryptographically verifiable guarantee that an extension follows stated objectives of safety. Safexten utilizes Nova and Circom to perform static analysis, validating that the input extension's JavaScript code does not invoke any methods from a predefined deny list. In particular, Safexten also generates a cryptographic hash of the extension's code, ensuring integrity. 
On a typical 100 KB extension, Safexten generates a proof of safety in about seven minutes on a standard laptop, which can be verified in less than a second.

\end{abstract}
\section{Introduction}
Browser extensions are software modules that enhance the functionality of web browsers by
modifying the form and function of web pages that are loaded in the browser's memory. Installations of browser extensions have continued to increase since the introduction of the Chrome Web Store in 2010. According to one report \cite{LayerX2025}, nearly all employees have browser extensions installed. More recently, the desire to use generative AI within the browser has contributed to a  surge in extension installations and usage \cite{atwell2024ai}. Extensions
function in a coarse-grained permissions model. For example, ad blockers have permissions to access the data of users, and extensions that can access cookies may have permissions to view sensitive data. Malicious extensions can and have exploited
low user awareness to compromise the privacy and security of user data displayed on sensitive
web pages. A recent investigation has revealed that malicious browser extensions can steal sensitive data from popular AI services. One extension, which received Google's featured badge, was found to exfiltrate ChatGPT conversations to remote servers \cite{Bustan2025OX}.

App distribution channels such as Apple's App Store and Google's Chrome Web Store claim to perform rigorous checks of code before they are released. Apple's review process is mostly manual and often takes several days to complete \cite{AppleAppStoreGuidelines}. Google's published procedures for browser extension review \cite{chrome-review-process} state that certain categories of extensions receive greater scrutiny before they are published in the Chrome Store. They include extensions that request broad patterns in the \verb+host_permissions+ parameter, extensions that request for special data access, and extensions that have many lines of code. The review process includes both manual and automated systems. However, this way of checking extensions has some issues. The average time to review a browser extension in 2021 was less than 24 hours. In addition, some permission settings for browser extensions are so coarse-grained that they do not take into account individual's privacy preferences. As a result, many malicious browser extensions evade detection even after going through these checks and are installed by unsuspecting users \cite{fass2021doublex}.

Browser extensions, unlike binary executables, are open to user examination. The manifest and
the scripts that comprise an extension are relatively easy to download and extract from
web stores and other repositories of browser extensions. While this opens up the
possibility of subjecting any browser extension to a series of static and dynamic analysis tools,
it is not always feasible to defend against adversarial extensions for a number of reasons.
The biggest hurdle is that most users do not have the technical expertise to inspect and
understand the code in these script files. There are several tools available to analyze extension code, but they are abstruse for the average user since they are primarily intended for researchers and power users.

For relatively simple apps that avoid dangerous calls entirely, a possible solution would be for a benign browser extension developer to certify using Zero-Knowledge (ZK) proofs
that their module avoids a list of API functions that are known to be used to compromise user privacy. Browsers can quickly verify the authenticity of the proofs,
giving the user confidence that an installed extension avoids privacy-breaching functions. The goal of such a project would be to build a full-fledged static analyzer that could
prove the security of a given extension. 
One could theoretically develop a ZK implementation of a conventional static analyzer
for a lexical analyzer to detect tokens, a parser for constructing an abstract syntax tree either
explicitly or implicitly, and a method for conducting data flow analysis to find vulnerable code. DoubleX uses this approach in a non-zero-knowledge setting to detect ``benign-but-buggy'' browser extensions \cite{fass2021doublex}. However, each of the
individual components themselves are challenging to implement as zero-knowledge circuits primarily due to efficiency constraints. In
particular, implementing a stack circuit needed for the parser requires constructing a
memory system that proves that the last item to be pushed is the first to be popped, and that all
the values below the top of the stack remain unchanged after each stack operation such as
push and pop. Such a circuit would be large and slow to the point of making the entire
endeavor pointless with the currently available zero-knowledge tools. We adopt a more limited approach in which the browser developer certifies which tokens do and do not appear in their JavaScript source files and in the manifest.

Beyond web browsers, other applications including gaming engines such as Unreal and database engines such as PostgreSQL support software extensions. In these software ecosystems the extensions, usually called plug-ins, are distributed as precompiled binaries. Users generally do not have access to the source code written in high-level programming languages such as C++ or Rust. Further, these extensions are  generally not vetted by centralized distribution channels unlike in the case of browser extensions. Plug-in developers are not required to reveal their proprietary algorithms and code. 

\subsection{Key Contributions}
Our key contributions are as follows:

\textbf{Nova-based proofs of extension verification:}
We introduce Safexten, the first proving framework for browser extension safety verification using a folding-based proving scheme based on Nova \cite{nova}, a recursive zk argument system. Safexten can also be adapted to the verification of plug-in safety in other software ecosystems such as database engines and video production suites.

\textbf{Succinct proofs of browser extension verification:}
We achieve a proof size of around 12KB for extensions of any size. This characteristic makes Safexten well-suited for integration into browsers for quick verification.

\textbf{Built-in integrity checking:}
In addition to checking the safety of the extension, we calculate the Poseidon hash for the extension source file. The hash enables us to also use a standard hash check to ensure that unverified extensions or extensions that have been tampered with can be rejected quickly by the primary application. Computing the hash only adds a small overhead to the proof computation time.

\textbf{Privacy-preserving safety proofs:}
Our tool generates proofs of safety properties without the developer having to reveal proprietary code. In the case of browser extensions, where the extension source code is accessible to the client, Safexten enables developers to cryptographically demonstrate compliance with security policies during the submission process. For plug-ins in other software ecosystems where developers are not required to publish source code, tools such as Safexten can play an important role in assuring code safety. This moves toward a model of ``private proofs of safety,'' where automated verification can occur without exposing specific technical trade secrets to third parties.

Safexten uses static analysis to check the JavaScript code that comprises the browser extension for unsafe calls (those on a deny list). It is implemented using Nova. The step circuit for the Nova loop \cite{nova} is defined using Circom \cite{circom}. We rely on a set of deterministic finite automata to scan for suspicious tokens while avoiding false positives in comments, strings, and embedded JavaScript regular expressions.

\subsection{Related Work}
In this section, we present related prior results on browser extension safety and Zero Knowledge Proof (ZKP) systems, specifically focusing on methods relevant to the work presented here.

\subsubsection{Browser Extension Safety}
Prior work in browser extension safety falls into two categories: static and dynamic analysis. Static analysis examines an extension's source code before execution to identify vulnerabilities. Early Tools like \textit{VEX} \cite{VEXBandhakavi} used context-sensitive analysis to trace data flows in JavaScript. The goal is to detect the flow of sensitive data to suspicious data sinks such as remote servers. Subsequently, tools such as \textit{CROSSFIRE} introduced the concept of extension reuse vulnerabilities \cite{crossfire}. These are flaws in supposedly safe browser extensions that a web application can exploit to access sensitive user data. \textit{DoubleX} \cite{fass2021doublex} is a recently developed tool that more accurately models the flow of data between the components of an extension to detect benign-but-buggy extensions. Lightweight static approaches sometimes suffer from a high number of false alarms. 

Dynamic Analysis monitors an extension's behavior during execution to detect malicious activities at runtime. Early dynamic tools such as \textit{Hulk} \cite{hulk} used taint-tracking to monitor data flows in order to ensure that sensitive data is not transmitted to unauthorized external parties. Other dynamic systems employ ''shim'' techniques to intercept and verify calls against a security policy before execution \cite{IBEX}. Dynamic analysis incurs runtime performance overhead that may unacceptably slow down extensions. They also provide less code coverage compared to static analysis.

\subsubsection{Zero Knowledge Proofs}
We highlight key advancements in verifying regular expressions and incrementally verifiable computation (IVC).

\paragraph{Zero Knowledge Regex}
Proving that a private string matches a regular expression is a foundational primitive for verifying URL filtering or input validation. In the original \textit{zkregex} work, Gupta et al. showed how to convert Deterministic Finite Automata (DFA) into arithmetic circuits \cite{zk-regex}. However, naive implementations often suffer from circuit state explosion relative to the size of the input string and the complexity of the regex. This makes the approach unsuitable for Safexten which processes relatively large input files.

In order to address these efficiency bottlenecks, Raymond et al. introduced \textit{zkreg}, a distributed zero-knowledge system designed to handle large regular languages \cite{raymond2024efficient}. By utilizing a ``Feedback Commit-and-Prove'' scheme, \textit{zkreg} efficiently connects $\Sigma$-protocols with the Groth16 proof system. This results in $O(1)$ proof sizes and verifier costs. It uses the Aho-Corasick automata for multi-pattern matching. While this approach has some overlap with the methods proposed in this paper, the prover for \textit{zkreg} requires multiple server-class machines to produce proofs in a reasonable amount of time.

\paragraph{Incrementally Verifiable Computation (IVC) and Nova}
To verify the correct execution of long-running processes, systems often rely on Incrementally Verifiable Computation (IVC) \cite{IVC}. Such a system allows a prover to produce a proof $\pi_i$ for step $i$ by updating the proof $\pi_{i-1}$ from the previous step.

A significant breakthrough in this area is \textit{Nova} \cite{nova}, which constructs recursive zero-knowledge arguments using \textit{folding schemes}. Unlike prior recursive schemes \cite{BitanskyCCT13} which requires expensive circuit generation at every step, Nova reduces the task of checking two steps into checking a single folded step. 

The utility of folding schemes has been demonstrated in applications such as \textit{VimZ} \cite{vimz25pets}. This scheme is used for verifying image manipulation using folding-based zero-knowledge proofs. It proves that a publicly-released image was transformed from an original source according to a specific history of operations without revealing the original image itself.

\section{Background}
Our work depends on zero-knowledge proof systems to prove browser extension safety. In this section, we describe briefly various aspects of the zero-knowledge proof systems we use in our work.
\subsection{Non-Interactive Argument of Knowledge}

Let $\mathcal{R}$ be a relation over public parameters, an input structure, instance, and witness. A non-interactive argument of knowledge for relation $\mathcal{R}$ contains probabilistic poly-time  algorithms $(Setup, \mathcal{P}, \mathcal{V})$ denoting the setup, prover, and verifier functions, as well as a deterministic key generator $\mathcal{K}$. These functions are described below \cite{nova}:

\begin{itemize}
    \item $Setup(1^\lambda) \to (pp)$: Generates the public parameter using a security parameter $\lambda$ as input.
    \item $\mathcal{K}(pp, s) \to (pk, vk)$: outputs prover and verifier keys given public parameters $pp$ and input structure $s$.
    \item $\mathcal{P}(pk, x, w) \to \pi$: Given the prover key $pk$, input instance $x$ and witness $w$, the prover algorithm $P$ outputs a proof $\pi$.
    \item $\mathcal{V}(vk, x, \pi) \to \{0,1\}$: Given the verifier key $vk$, the instance $x$, and the proof $\pi$, the verifier accepts (outputs 1) or rejects (outputs 0).
\end{itemize}

These algorithms satisfy the following conditions:
\begin{enumerate}
    \item Completeness: If an honest prover $\mathcal{P}$ has a witness, then $\mathcal{P}$ can produce a proof that an honest verifier will always accept. That is, for any Probabilistic Polynomial Time (PPT) adversary $\mathcal{A}$,

\[
\Pr\left[ 
  \begin{gathered}
    \mathcal{V}(vk, x, \pi) = 1 \\
    \end{gathered}
     \middle| \,
  \begin{gathered}
    pp \leftarrow Setup(1^\lambda)\\
    (s,(x,w))\leftarrow\mathcal{A}(pp)  \\
    (pp,s, x, w) \in \mathcal{R} \\
    (pk, vk)\leftarrow\mathcal{K}(pp, s) \\
    \pi\leftarrow\mathcal{P}(pk, x, w)\\
    \end{gathered}
\right] = 1
\]

\vspace{0.5cm}

\item Knowledge Soundness: The argument is knowledge-sound if for all PPT adversaries, there exists a PPT extractor $\mathcal{E}$ that when provided with the proof can extract the witness. 

If an adversary $\mathcal{A}$ can convince the verifier about the knowledge of $w$, then there exists an extractor that can extract $w$. Formally, the algorithm satisfies knowledge soundness if for every PPT adversary $\mathcal{A}$, there exists a PPT extractor $\mathcal{E}$ such that for all randomness $\rho$

\[
\Pr\left[ 
  \begin{gathered}
    \mathcal{V}(vk, x, \pi) = 1 \\
    (pp, s, x, w) \notin \mathcal{R} \\
    \end{gathered}
     \middle| \,
  \begin{gathered}
    pp\leftarrow Setup(1^\lambda)\\
    (s, x, \pi) \leftarrow\mathcal{A}(pp, \rho)\\
    (pk, vk) \leftarrow\mathcal{K}(pp, s)\\
    w \leftarrow\mathcal{E}(pp,\rho)\\
    \end{gathered}
\right] = \mathrm{negl}(\lambda)
\]

\end{enumerate}

\subsection{Incrementally Verifiable Computation}

Incrementally Verifiable Computation (IVC), introduced by Valiant \cite{IVC}, is an extension of verifiable computation algorithm. Here the  prover has a given function $F$ and an initial input $z_0$, and wishes to compute $z_i = F^{i}(z_0)$ and provide a proof $\Pi_i$ that $z_i$ is computed correctly given the proof $\Pi_{i-1}$ for $z_{i-1} = F^{i-1}(z_0)$. We provide a formal definition of IVC below.

An IVC Scheme consists of three PPT algorithms $(Setup, \mathcal{P}, \mathcal{V})$ denoting the setup, prover, and verifier functions. It also includes a deterministic key generator $\mathcal{K}$. These algorithms are described below \cite{nova}.

\begin{itemize}
    \item $Setup(1^\lambda) \to (pp)$: Generates the public parameter using a security parameter $\lambda$ as input.
    \item $\mathcal{K}(pp, s) \to (pk, vk)$: outputs prover and verifier key given public parameters $pp$ and input structure $s$.
    \item $\mathcal{P}(pk, i, z_0, z_i, w_{i-1}, \Pi_{i-1}) \to \Pi_i$: Here $w_{i-1}$ is the auxiliary input used by $F$ to compute $z_i$
    \item $\mathcal{V}(vk, i, z_0, z_i, \Pi_i) \to \{0, 1\}$: 1 if the verifier accepts, 0 otherwise
\end{itemize}

These algorithms satisfy the following conditions:

\begin{itemize}
    \item Perfect completeness: if for any PPT adversary $\mathcal{A}$
    \[
\Pr\left[ 
  \begin{gathered}
    \mathcal{V}(vk, i, z_0, z_i, \Pi_i) = 1 \\
    \end{gathered}
     \middle| \,
  \begin{gathered}
    pp \leftarrow Setup(1^\lambda)\\
    F,(i,z_0,z_i,z_{i-1},\omega_{i-1},\Pi_{i-1}) \leftarrow \mathcal{A}(pp) \\
    (pk,vk) \leftarrow \mathcal{K}(pp,F) \\
    z_i = F(z_{i-1},\omega_{i-1}) \\
    \mathcal{V}(vk,i-1,z_0,z_{i-1},\Pi_{i-1}) = 1,\\
    \Pi_i \leftarrow \mathcal{P}(pk,i,z_0,z_i;z_{i-1},\omega_{i-1},\Pi_{i-1}) \\
    \end{gathered}
\right] = 1
\]
    \item Knowledge Soundness if for any constant $n \in N$ and for any PPT adversary $\mathcal{A}$ there exists a PPT extractor $\mathcal{E}$ such that

\[
\Pr\left[ 
  \begin{gathered}
    z_n = z, where \\
    z_{i+1}\leftarrow F(z_i,\omega_i) \\
    \forall i \in \{0, ... , n-1\}\\
    \end{gathered}
     \middle| \,
  \begin{gathered}
    pp \leftarrow Setup(1^\lambda) \\
    (F, (z_0, z), \Pi) \leftarrow \mathcal{A}(pp, r)  \\
    \{w_0, ... , w_{n-1}\} \leftarrow \mathcal{E}(pp, r)  \\
    \end{gathered}
\right] 
\]$\approx$
\[
\Pr\left[ 
  \begin{gathered}
    \mathcal{V}(vk, (n, z_0, z), \Pi) = 1 \\
    \end{gathered}
     \middle| \,
  \begin{gathered}
    pp \leftarrow Setup(1^\lambda) \\
    (F, (z_0, z), \pi) \leftarrow \mathcal{A}(pp, r) \\
    (pk, vk) \leftarrow \mathcal{K}(pp, F)\\
    \end{gathered}
\right]
\]
where $r$ denotes an arbitrarily long random tape.
\end{itemize}


A standard way of achieving IVC is to use a Succinct Non-Interactive Argument of Knowledge (SNARK) \cite{BCCT13} to produce a non-interactive proof at each stage of the iteration of the function $F$. This approach is very expensive because it needs a trusted setup. Bowe et al. \cite{Bowe_Grigg_Hopwood_2019} defined an efficient recursive approach called Halo, in which they avoided the trusted setup step using the discrete log assumption over a certain family of elliptic curves. However, this increases the complexity of the verifier's algorithm.

\subsection{Nova Recursive Proofs}

In this section we summarize the key aspects of an IVC scheme called Nova by Kothapalli et al \cite{nova}. They presented a folding scheme which they then used in constructing proofs for incrementally verifiable computations of the form $z_n = F^{n}(z_0)$. Given a relation $\mathcal{R}$ and two instances $S_1$ and $S_2$ a folding scheme for $\mathcal{R}$ creates an instance $S$ such that $S \in \mathcal{R}$ if and only if both $S_1 \in \mathcal{R}$ and $S_2 \in \mathcal{R}$. In Nova the relation $\mathcal{R}$ consists of committed relaxed R1CS instances. We provide a formal definition below.

\subsubsection*{Committed Relaxed R1CS (Definition 12 of \cite{nova})}
The committed relaxed R1CS structure consists of sparse matrices $A, B, C \in \mathbb{F}^{m\times m}$ where $\mathbb{F}$ is a finite field and $m \in \mathbb{N}$ and a commitment scheme $Com$ over $\mathbb{F}$. A committed relaxed R1CS instance is a tuple ${(\bar{E}, u, \bar{W}, x)}$ where $\bar{E}, \bar{W}$ are commitments, $u \in \mathbb{F}$ and $x \in \mathbb{F}^l$ where $l \in \mathbb{N}$ are public inputs and outputs. An instance ${(\bar{E}, u, \bar{W}, x)}$ is satisfied by a witness ${(E, r_E, W, r_W)} \in (\mathbb{F}^m, \mathbb{F}, \mathbb{F}^{m-l-1}, \mathbb{F})$ if $\bar{E}, \bar{W}$are the commitments of $E, W$ and $r_E, r_W$ are opening randomness used in the commitment scheme and $(A \cdot Z) \circ (B \cdot Z) = u(C\cdot Z) + E$ where $Z = (W, x, u)$. 

Construction 1 of \cite{nova} presents a folding scheme for committed relaxed R1CS. In this protocol, the verifier holds two instances of committed relaxed R1CS. The prover, in addition to the instances, also holds witnesses to those instances. At the end of the protocol the prover and the verifier output the folded committed relaxed R1CS instance and the prover holds the witness for the folded instance.

\subsubsection{IVC Scheme}
We now briefly describe the Nova IVC scheme using which a prover proves that $z_n=F^{(n)}(z_0)$, where $n\ge 0$ is a fixed integer, $z_0$ is the initial public input to the prover, and $F$ is a polynomial-time computable function. In each iteration, the prover computes an augmented function $F'$ as described in the following. Primarily, $F'$ wraps within it the given function $F$. It accepts as input (i) the current value $z_i$, (ii) the initial input $z_0$, (iii) the committed relaxed R1CS instance $U_i$ representing the the previous steps $1,\ldots, i-1$, (iv) the R1CS instance $u_i$ that represents the correct execution of Step $i$, (v) the error term $E$. The function $F'$ first computes $z_{i+1}=F(z_i)$. Then, it uses the non-interactive folding scheme's verifier to fold $u_i$ and $U_i$ into instance $U_{i+1}$ and to verify that $u_i$ and $U_i$ have been correctly folded into $U_{i+1}$. The prover then computes and output $u_{i+1}$ using $z_{i+1}$. The final IVC proof can be sent to the IVC verifier for verification.

\section{Motivation and Design Strategies}

In this section we examine the limitations in the existing models of trust for extension safety. We then justify the choice of zero-knowledge proof systems as the foundation for our tool.

\subsection{Approaches to the Problem}

\textbf{Security checks by extension store.} This is the most common security mechanism. In this system, automated tools are initially used to detect well-known malicious patterns such as calls to the \textbf{eval} function \cite{AppleAppStoreGuidelines}. Extension submissions can be rejected for many reasons, including having new  developer accounts, having code longer than some threshold, requiring sensitive permissions or using obfuscated code. Next, human moderators perform quality assurance tests to determine if the requested permissions align with the stated functionality. 

\textit{Strengths}: This model seeks to establish a uniform (although basic) level of security for all browser extensions. Through this, it prevents the distribution of extensions that attempt to deploy common threats. Consequently, the vast majority of casual attempts to create malicious extensions fail to become widely distributed.

\textit{Weaknesses}: The process of checking for extension security in web stores is not shown to the user, which is a form of security through obscurity. As a result, both extension users and store owners are left with a false sense of safety. In addition, this can leave developers in the dark about the reasons why a specific submission was rejected. With a human in the loop, it is possible for a level of arbitrariness to creep in. Most importantly, the process creates a trusted centralized entity and a single point of failure.  A secondary concern is that browser extension developers need to submit all of their source code to the store, potentially leaving them with the loss of intellectual property. Finally, browser users are forced to accept whatever blanket policies are used by the web store. This may cause false positives or false negatives for a particular user's preferences.

\textbf{Client-side dynamic monitoring.} Most modern browsers for the desktop incorporate runtime security features, such as Content Security Policies (CSPs) and sandboxing \cite{MDNCSP}. These security features are activated when the extension is running in the browser. They allow the system to focus on preventing runtime threats. CSPs allows developers to specify which external resources can be loaded. The client-side monitor is responsible for enforcing these constraints. The runtime sandbox isolates the extension's code and data from other extensions and from the browser itself. Researchers also perform dynamic analysis by taint tracing \cite{arcanum}, allowing them to trace the paths through which data is processed by the extension to see what happens during a given input.

\textit{Strengths:} By examining the execution of the extension, this method can stop malicious JavaScript method calls that have evaded human scrutiny at the extension store. By comparing actions against stated policies and permissions, dynamic analysis can limit the amount of damage caused by an extension. Isolation and fine-grained control ensure that a malicious actor does not bring down the entire browser.

\textit{Weaknesses:} Dynamic monitoring can slow down the browser by increasing runtime performance overhead. Most importantly, it only detects malice during execution of the extension and cannot provide a guarantee of the code's safety or integrity before it is installed in the browser. Sophisticated research tools for dynamic tracing require substantial change to the browser code before it can be deployed \cite{WebTracer}.

\textbf{Traditional static analysis.} Researchers and developers can run independent static analysis tools.  Some tools use pattern matching and token recognition to detect  calls to functions and APIs that may breach user privacy. Other tools analyze data flow between sections of code to detect potential flow of information from sensitive data sources to external data sinks \cite{fass2021doublex}. 

\textit{Strengths:} Static analysis tools can analyze large swaths of code. It can ensure that every callable function is tested for the presence of malicious code. Also, since the analysis is done prior to runtime, there is no overhead when the browser extension actually runs. Since static analysis is performed prior to deployment, protections do not depend on the computational abilities of the client machine.  It is possible to update the analyzer code without the browser code itself having to be changed. Static analysis provides the highest confidence in a code's potential behavior and is necessary for assurance {\em before} installation.

\textit{Weaknesses:} As with security checks conducted by the extension store, developers are required to expose their complete source code to the researcher to prove that the analysis was performed correctly. While static analysis can detect most attempts to breach privacy it does not test all possible inputs. In certain cases it may be possible to manufacture inputs that trigger implementation flaws in the JavaScript runtime and cannot be caught by the static analyzer.

\subsection{Rationale for ZK Proofs}

The need to place trust in an opaque and centralized verification system that the user cannot control is the primary reason that existing methods fail to adequately protect users from malicious extensions. Alternate methods such as dynamic analysis with taint tracking can be more accurate but also can have a large performance overhead to detect breaches of privacy. Zero-Knowledge Proofs (ZKPs) resolve this by allowing a Prover (the developer) to cryptographically convince a Verifier (the user) of a statement (the code is safe) without the user having to read the source or the developer having to even reveal the source.

\textbf{Trustless verification and confidentiality.} Safexten eliminates the need for the browser user to trust a human auditor or  view the extension's JavaScript code. The Prover can generate a ZK proof that guarantees: (1) The extension's JavaScript code does not invoke any methods from a predefined list of disallowed methods; and (2) The generated hash is bound to the verified code. 

\textbf{Selection of Nova for static analysis.} Our static analysis circuit, implemented as a deterministic finite automaton in Circom, involves an iterative check against every function invocation in the source. This approach fits with the incremental verification scheme used in folding schemes. Nova allows the prover to generate a small proof that aggregates the results of the entire computation. The ability to verify these small proofs quickly makes it practical for use in real-world deployments.

In environments with publicly available extension source code, verification by Safexten and by extension stores can be considered complementary approaches. For instances where plug-ins review by third parties is not available, ours is a viable approach for safety assurance.

\section{Main Protocol}

In this section, we provide an overview of the trust model and security assumptions followed by a description of our protocol, which we will call Safexten. We then define a Nova-based circuit for verifying policy satisfaction in a given browser extension.

Our zero-knowledge static analyzer and prover conceptually processes the given browser extension one character at a time. The character is processed in parallel by two interacting finite automata (Figure 1). One of the automata tracks tokens of interest while the other automaton checks that the detected token does not appear in text that should be ignored (comments, literal strings, regular expressions). When a token of interest is detected, the analyzer can perform an action, such as incrementing the count of appearances of the token. The output of the prover can be then used for further decision making, such as ensuring that a certain minimum or maximum be met for each token. Our current implementation only performs set membership. That is, if the detected token appears in a given list a flag is raised. This approach is also a feature of some static analysis tools such as \texttt{tarnish} \cite{tarnish}. It should be noted here that \texttt{tarnish} performs other checks beyond keyword filtering. Although our current implementation only checks for set membership, it can be easily modified to count the number of occurrences of keywords and compare these counts against each other or to constants. 

In addition to detecting tokens, the analyzer computes a Poseidon hash of the given input string (not shown in Figure 1). For efficiency reasons, characters are processed in large batches. The details are described in Section 5. We assume here that a trusted-third party also has temporary access to the source code to generate a hash for it for integrity checking.

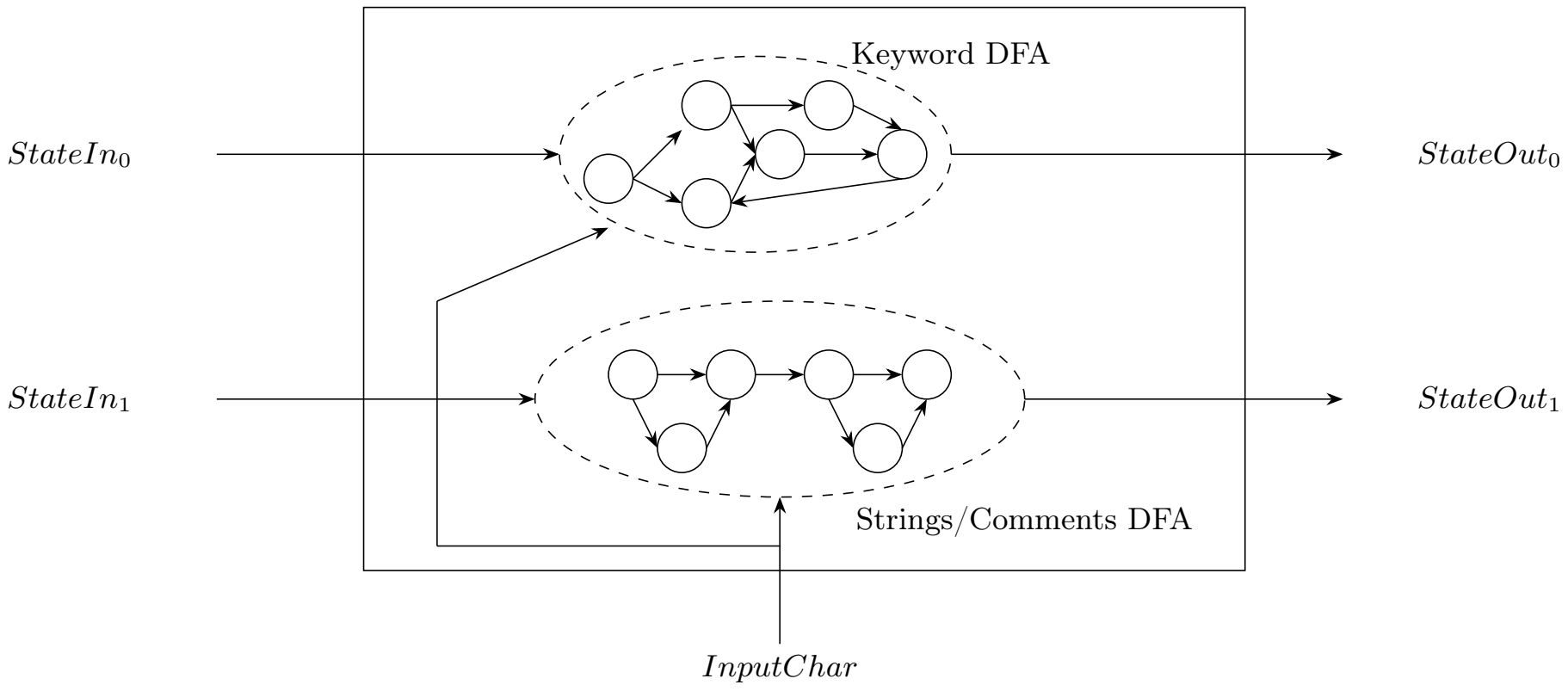
\begin{figure}
\centering
\resizebox{1\textwidth}{!}{%
\begin{circuitikz}
\tikzstyle{every node}=[font=\footnotesize]
\draw  (7.5,14.75) rectangle (16.5,9);
\draw  (11,13.75) circle (0.25cm);
\draw  (12.25,13.75) circle (0.25cm);
\draw  (10.25,13) circle (0cm);
\draw  (10,13) circle (0.25cm);
\draw  (11,12.75) circle (0.25cm);
\draw  (11.75,13.25) circle (0.25cm);
\draw  (13,13.25) circle (0.25cm);
\draw [->, >=Stealth] (10.25,13) -- (10.75,13.5);
\draw [->, >=Stealth] (10.25,13) -- (10.75,12.75);
\draw [->, >=Stealth] (11.25,13.75) -- (12,13.75);
\draw [->, >=Stealth] (11.25,12.75) -- (11.5,13.25);
\draw [->, >=Stealth] (11.25,13.75) -- (11.5,13.25);
\draw [->, >=Stealth] (12.5,13.75) -- (13,13.5);
\draw [->, >=Stealth] (12,13.25) -- (12.75,13.25);
\draw [->, >=Stealth] (13,13) -- (11.25,12.75);
\draw [ dashed] (11.5,13.25) ellipse (2cm and 1cm);
\draw  (10.25,10.75) circle (0cm);
\draw  (10.25,11) circle (0.25cm);
\draw  (11.25,11) circle (0.25cm);
\draw  (12.25,11) circle (0.25cm);
\draw  (13.25,11) circle (0.25cm);
\draw  (10.75,10.25) circle (0.25cm);
\draw  (12.75,10.25) circle (0.25cm);
\draw [->, >=Stealth] (10.5,11) -- (11,11);
\draw [->, >=Stealth] (11.5,11) -- (12,11);
\draw [->, >=Stealth] (12.5,11) -- (13,11);
\draw [->, >=Stealth] (10.25,10.75) -- (10.5,10.25);
\draw [->, >=Stealth] (11,10.25) -- (11.25,10.75);
\draw [->, >=Stealth] (12.25,10.75) -- (12.5,10.25);
\draw [->, >=Stealth] (13,10.25) -- (13.25,10.75);
\draw [ dashed] (11.75,10.75) ellipse (2.5cm and 1cm);
\draw [->, >=Stealth] (6,13.25) -- (9.5,13.25);
\draw [->, >=Stealth] (6,10.75) -- (9.25,10.75);
\draw [->, >=Stealth] (13.5,13.25) -- (17.5,13.25);
\draw [->, >=Stealth] (14.25,10.75) -- (17.5,10.75);
\node [font=\footnotesize] at (13.5,14.25) {Keyword DFA};
\node [font=\footnotesize] at (14.25,9.5) {Strings/Comments DFA};
\node [font=\footnotesize] at (4.5,13.25) {$StateIn_0$};
\node [font=\footnotesize] at (4.5,10.75) {$StateIn_1$};
\node [font=\footnotesize] at (19,13.25) {$StateOut_0$};
\node [font=\footnotesize] at (19,10.75) {$StateOut_1$};
\draw [->, >=Stealth] (11.75,8.25) -- (11.75,9.75);
\draw [short] (11.75,9.25) -- (11.75,9.25);
\draw [short] (11.75,9.25) -- (8.25,9.25);
\draw [short] (8.25,9.25) -- (8.25,11.75);
\draw [->, >=Stealth] (8.25,11.75) -- (10,12.5);
\node [font=\footnotesize] at (11.75,8) {$Input Char$};
\end{circuitikz}
}%

\label{fig:my_label1}
\caption{Conceptual view of a single iteration of the static analyzer/prover}
\end{figure}

\begin{figure}
    \centering
    \begin{tikzpicture}[
    node distance=0.8cm and 2cm,
    box/.style={rectangle, draw, thick, minimum width=2.5cm, minimum height=0.8cm},
    dottedbox/.style={rectangle, draw, thick, dotted, minimum width=5cm, minimum height=0.8cm},
    entity/.style={font=\Large},
    >={Stealth[length=3mm]}]

\node[entity] (prover) at (6,0) {Prover};
\node[entity] (verifier) at (12,0) {Verifier};

\draw[dashed, thick] (prover) -- ++(0,-8);
\draw[dashed, thick] (verifier) -- ++(0,-8);



\node[box, below=1cm of prover, fill=white] (beta) {$S_f \leftarrow DFA(s)$};
\node[box, below=0.3cm of beta, fill=white] (piB) {$\pi_{S_f} \leftarrow \mathcal{P}(s \to S_f)$};


\draw[->, thick] (6,-4.5) -- node[above, font=\small, align=center] {$S_f, \pi_{S_f}, h_s$} (12,-4.5);

\node[box, below=5cm of verifier, minimum width=3cm, fill=white] (v1) {$\mathcal{V}(\pi_{S_f}, h_s, h_{S_f})$};


\end{tikzpicture}
    \caption{Overview of the protocol. 
    $s$ = JavaScript (source) as a string; 
    $S_f$ = final state of the DFA after reading string $s$; 
    $\mathcal{P}$ = Prover; $\pi_{S_f}$ = Proof; 
    $h_s$ = Poseidon Hash of $s$; $\mathcal{V}$ = Verifier}
    \label{fig:mainproto}
\end{figure}
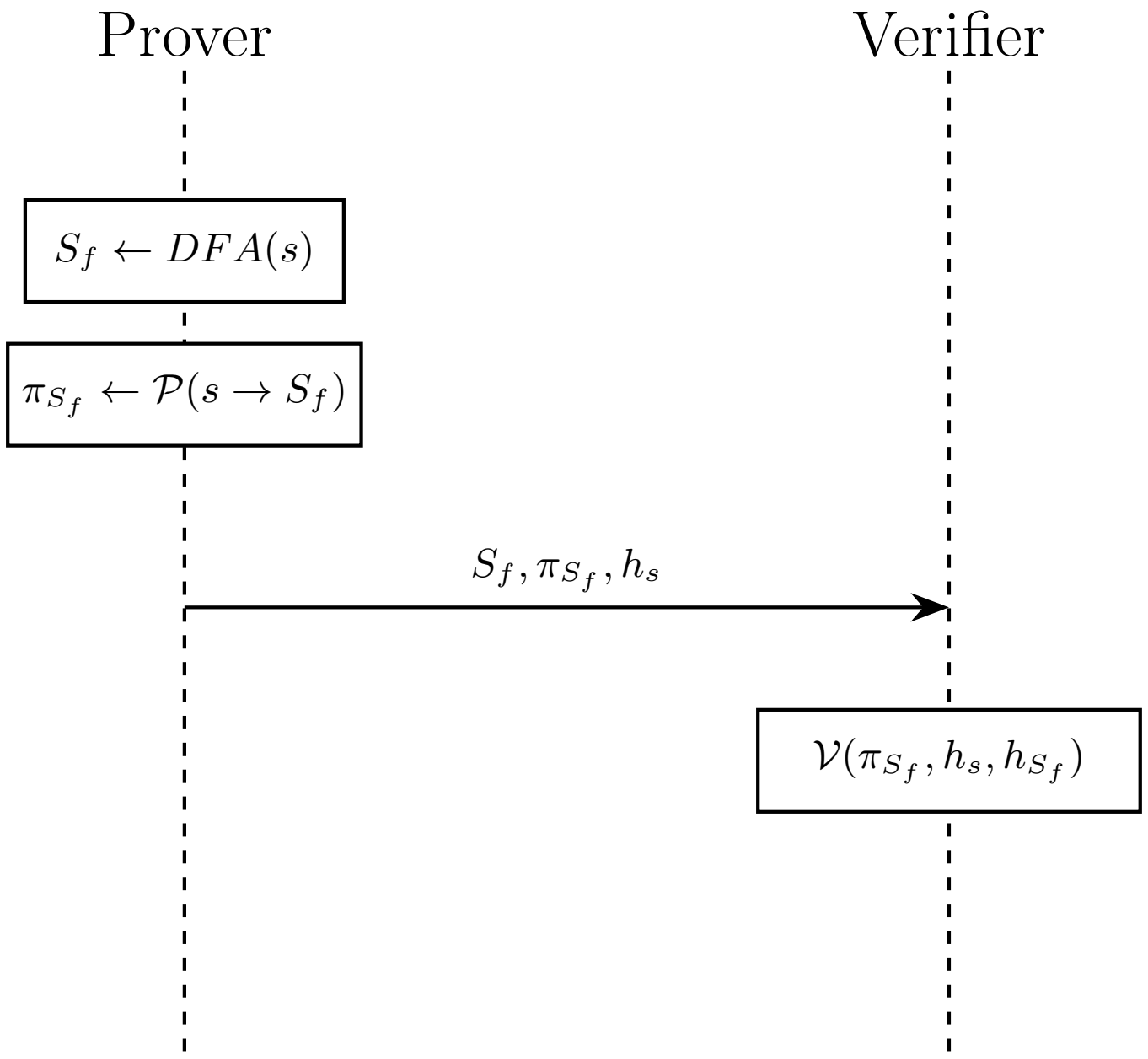

\subsection{Security Goals}

Our protocol is applicable in situations where an external extension author, is considering the installation of the author's browser extension to augment the browser's capabilities. We assume that the user does not know how the extension functions. The goal is to ensure that the extension conforms to the publicly stated policies for safe extension. This includes checking for both the absence of calls to unsafe APIs and the presence of required entries in the manifest. Safeexten should guarantee that (1) the certificate of policy compliance is tied to the specific browser extension that it purports to apply to and (2) accurately ensures that policy compliance is enforced. In addition, the system should efficiently handle the largest extensions both in terms of running time and main memory usage. The compact certificates produced by the protocol should be easily verifiable within the browser itself.
\subsection{Adversarial Model}

We consider an adversary with the ability to intercept or manipulate any number of messages between the prover and the verifier. The adversary runs in probabilistic polynomial time. We assume that the following cryptographic protocols are secure under the attack of such an adversary: 

\begin{itemize}
    \item Poseidon Hash: This is a cryptographic hash function that works especially well with arithmetic circuits. This hash function is collision resistant and preimage resistant. 
    \item Nova Recursive Folding Scheme: This is a protocol for incrementally verifiable computation. We assume that it is hard to forge a ZK argument of knowledge. 
\end{itemize}
\subsection{Overview of Safexten}
Through Safexten an extension author can prove that their software is policy-conformant. The protocol has two phases: 
\begin{itemize}
    \item Proving Phase: The prover uses an Aho-Corasic DFA to compute the final state when the automaton is given the characters of the extension as input. It then generates a Nova proof for this computation and sends it to the verifier.
    \item Verification Phase: The verifier confirms that the proof and the hash of the input file are correct.
\end{itemize}
\section{Implementation}
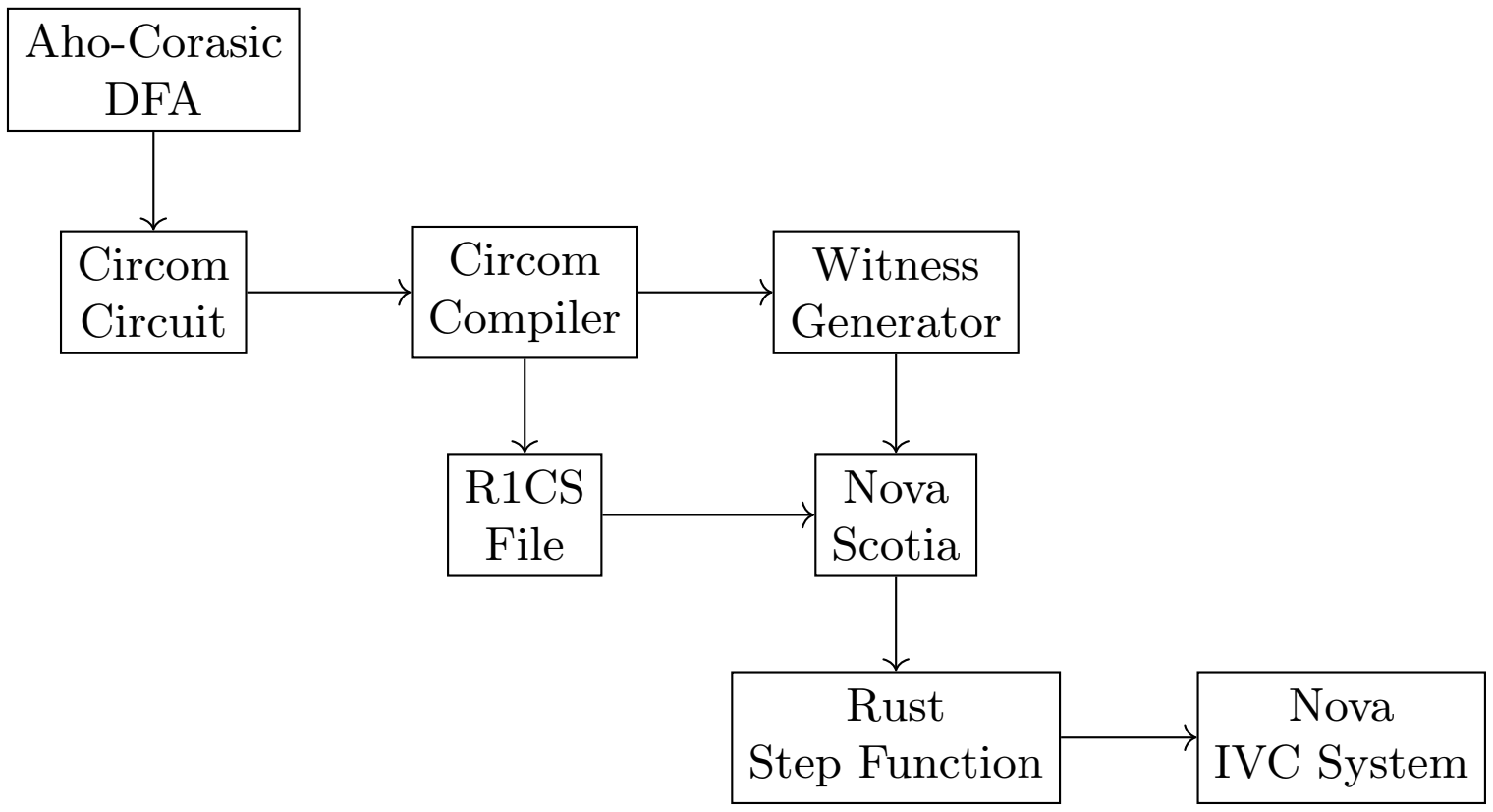
\begin{figure}

\centering
\begin{tikzpicture}[node distance=2cm, auto]
    \node[draw, rectangle, align=center, ] (source) {Aho-Corasic\\DFA};
    \node[draw, rectangle, align=center, below of=source, node distance=1.5cm] (circom) {Circom\\Circuit};
    \node[draw, rectangle, align=center, right of=circom, node distance=2.5cm] (circom_compiler) {Circom\\Compiler};
    \node[draw, rectangle, align=center, below of=circom_compiler, node distance=1.5cm] (r1cs) {R1CS\\File};
    \node[draw, rectangle, align=center, right of=r1cs, node distance=2.5cm] (nova_scotia) {Nova\\Scotia};
    \node[draw, rectangle, align=center, above of=nova_scotia, node distance=1.5cm] (witness_gen) {Witness\\Generator};
    \node[draw, rectangle, align=center, below of=nova_scotia, node distance=1.5cm] (rust_step) {Rust\\Step Function};
    \node[draw, rectangle, align=center, right of=rust_step, node distance=3cm] (nova) {Nova\\IVC System};

    \draw[->] (source) -- (circom);
    \draw[->] (circom) -- (circom_compiler);
    \draw[->] (circom_compiler) -- (r1cs);
    \draw[->] (circom_compiler) -- (witness_gen);
    \draw[->] (r1cs) -- (nova_scotia);
    \draw[->] (witness_gen) -- (nova_scotia);
    \draw[->] (nova_scotia) -- (rust_step);
    \draw[->] (rust_step) -- (nova);
\end{tikzpicture}
\caption{Toolchain for generating the Nova step function from a Circom circuit}
\label{fig:toolchain}
\end{figure}

Our implementation of Safexten\footnote{\url{https://anonymous.4open.science/r/safexten-64F8/README.md}} uses the Nova folding-based IVC system. Nova expects the iterated step function $F$ to be specified in the form of a circuit. Circom is a stable and well-supported library for defining circuits for use in zero-knowledge systems. It includes a domain-specific language whose syntax is reminiscent of the C programming language. The Circom compiler ingests a circuit description and outputs two files: a R1CS file representing the circuit constraints and a witness generator file (a C++ program). However, Nova requires the step function to be specified as a Rust structure. Therefore, we use Nova Scotia as a bridge between Circom and Nova. Nova Scotia takes in as input the R1CS file and witness generator file produced by the Circom compiler, and produces a Rust object that implements the required step circuit interface that Nova can use. The overall toolchain is depicted in Figure \ref{fig:toolchain}.

\subsection{Circuit Design}
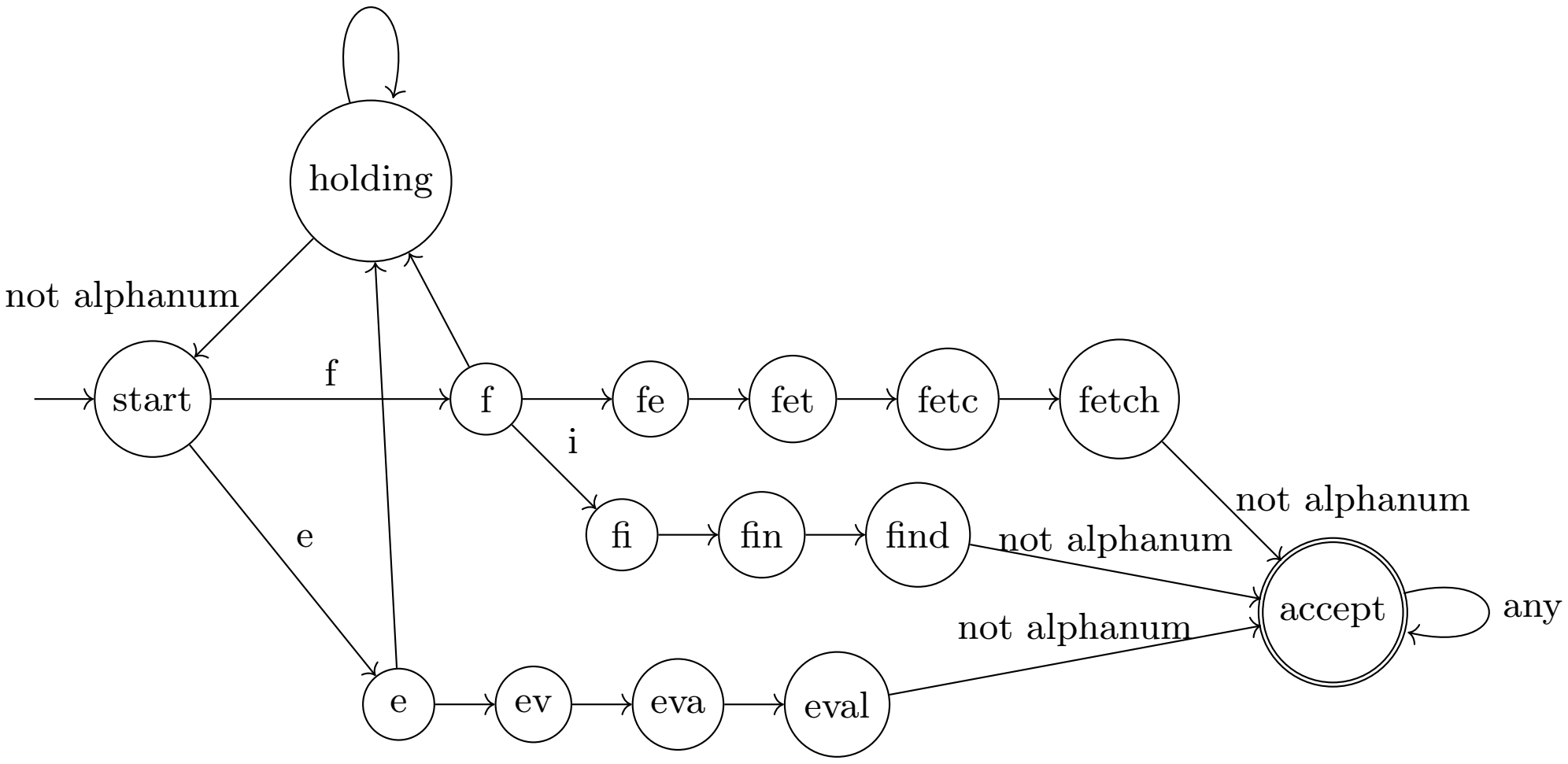
\begin{figure}[htbp]
    \centering

\begin{tikzpicture}[scale=0.6,
    state/.style={circle, draw, minimum size=0.6cm},
    accept/.style={circle, draw, double, minimum size=0.6cm},
    cluster/.style={draw, rounded corners, inner sep=10pt},
    every edge/.style={draw, -stealth}
]

\node[coordinate] (initial) {};

\node[state, right=0.5cm of initial] (start) {start};

\draw[->] (initial) -- (start);

\node[state, above right=of start] (holding) {holding};

\node[state, right=2cm of start, fill=white] (f) {f};

\node[state, below right=2.0cm and 1.5cm of start, fill=white] (e) {e};
\node[state, right=0.5cm of e, fill=white] (ev) {ev};
\node[state, right=0.5cm of ev, fill=white] (eva) {eva};
\node[state, right=0.5cm of eva, fill=white] (eval) {eval};

\node[state, right=0.75cm of f, fill=white] (fe) {fe};
\node[state, right=0.5cm of fe, fill=white] (fet) {fet};
\node[state, right=0.5cm of fet, fill=white] (fetc) {fetc};
\node[state, right=0.5cm of fetc, fill=white] (fetch) {fetch};

\node[state, below right=1cm of f, fill=white] (fi) {fi};
\node[state, right=0.5cm of fi, fill=white] (fin) {fin};
\node[state, right=0.5cm of fin, fill=white] (find) {find};

\node[accept, below right=of fetch] (accept) {accept};

\draw[->] (start) -- node[above] {f} (f);
\draw[->] (start) -- node[above right] {e} (e);

\draw[->] (holding) edge[loop above] node[above] {} (holding);
\draw[->] (holding) -- node[left] {not alphanum} (start);
\draw[->] (f) -- (holding);
\draw[->] (e) -- (holding);

\draw[->] (f) -- (fe);
\draw[->] (fe) -- (fet);
\draw[->] (fet) -- (fetc);
\draw[->] (fetc) -- (fetch);

\draw[->] (e) -- (ev);
\draw[->] (ev) -- (eva);
\draw[->] (eva) -- (eval);

\draw[->] (f) -- node[above right] {i} (fi);
\draw[->] (fi) -- (fin);
\draw[->] (fin) -- (find);

\draw[->] (eval) -- node[above] {not alphanum} (accept);
\draw[->] (fetch) -- node[right] {not alphanum} (accept);
\draw[->] (find) -- node[above] {not alphanum} (accept);

\draw[->] (accept) edge[loop right] node[right] {any} (accept);

    
    

\end{tikzpicture}
        \caption{A DFA for the keywords \texttt{fetch}, \texttt{find}, and \texttt{eval}}
    \label{fig:example-DFA}
\end{figure}

The Nova circuit has three levels of abstraction. The innermost level expresses the two interacting
DFAs. The first DFA detects the keywords, while the second DFA checks if the keyword is inside
a comment, quotation, or regular expression. The keyword DFA is generated by executing a
python program that generates Circom code for the transition function of an Aho-Corasic DFA. Given a list of keywords, the program
generates a Trie, but without the fail edges found in an Aho-Corasic DFA \cite{acdfa}. The Trie is then converted into a DFA (Figure \ref{fig:example-DFA}).

When the DFA matches the prefix of one of the user-specified keywords, but one that cannot be
extended to match the keyword itself, the DFA enters a special holding state. The state
indicates the DFA has encountered a lexical token that does not represent part of a keyword and hence does not interest the prover. The DFA
returns to the starter state on encountering a non-alphanumeric
character. The DFA enters the accept state if it encounters one of the keywords followed by a
non-alphanumeric character. In order to avoid false positives, the keyword DFA goes to the start state when the second DFA detects that the current input character is in a
string, a comment, or a regular expression. The keyword DFA has a relatively compact circuit.
The Circom compiler reports that the number of non-linear constraints is 362 for a DFA that recognizes 5 keywords. The number of constraints grows linearly with the number of states of the DFA and hence the number of keywords.

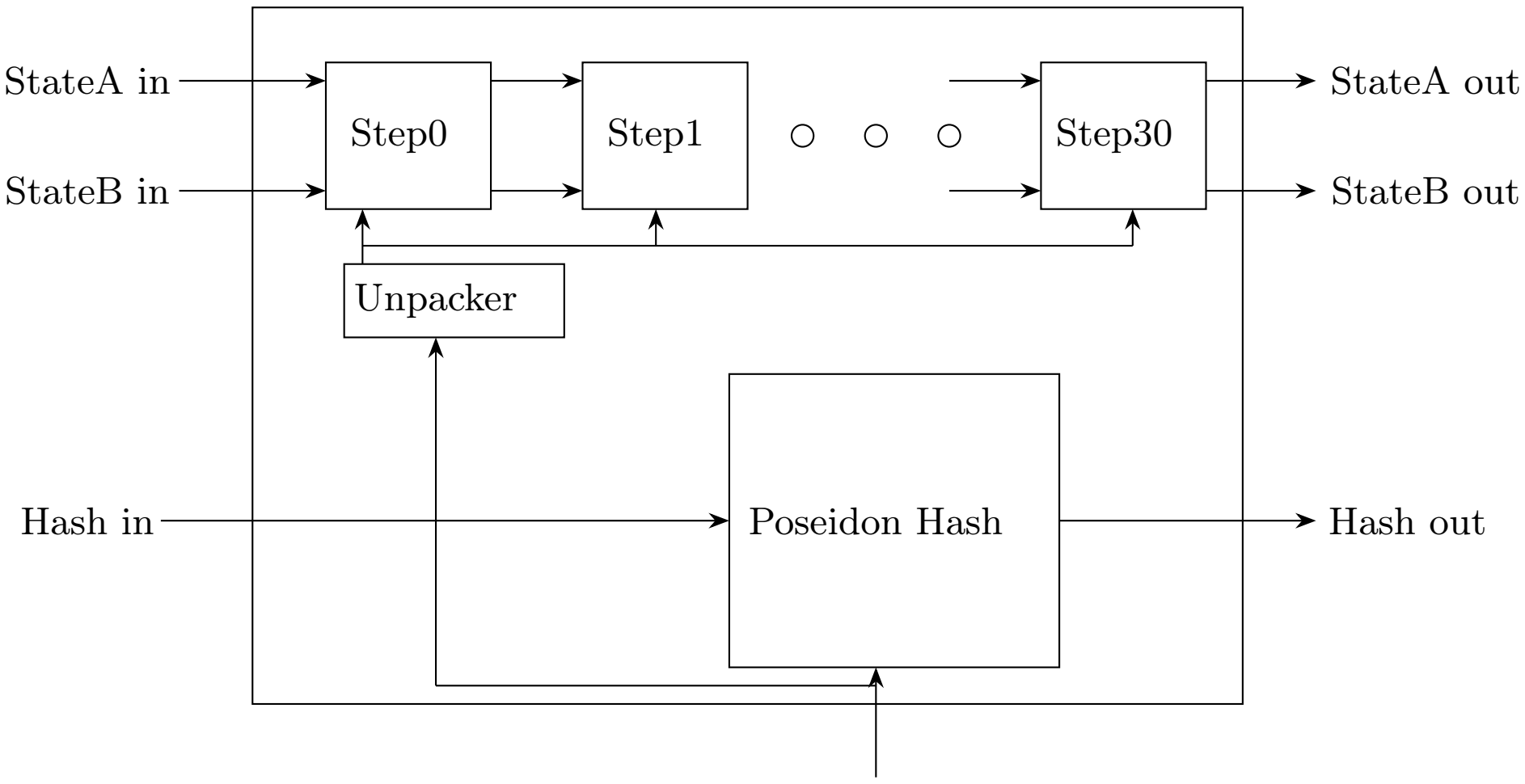
\begin{figure}
\centering

\begin{circuitikz}[scale=0.6]
\tikzstyle{every node}=[font=\footnotesize]
\draw  (4,15.75) rectangle (17.5,6.25);
\draw  (5,15) rectangle (7.25,13);
\draw  (8.5,15) rectangle (10.75,13);
\draw  (14.75,15) rectangle (17,13);
\draw  (5.25,12.25) rectangle (8.25,11.25);
\draw  (10.5,10.75) rectangle (15,6.75);
\draw [->, >=Stealth] (12.5,5.25) -- (12.5,6.75);
\draw [short] (6.5,6.5) -- (12.5,6.5);
\draw [->, >=Stealth] (6.5,6.5) -- (6.5,11.25);
\draw [->, >=Stealth] (5.5,12.25) -- (5.5,13);
\draw [short] (5.5,12.5) -- (16,12.5);
\draw [->, >=Stealth] (9.5,12.5) -- (9.5,13);
\draw [->, >=Stealth] (16,12.5) -- (16,13);
\draw [->, >=Stealth] (3,14.75) -- (5,14.75);
\draw [->, >=Stealth] (7.25,14.75) -- (8.5,14.75);
\draw [->, >=Stealth] (13.5,14.75) -- (14.75,14.75);
\draw [->, >=Stealth] (17,14.75) -- (18.5,14.75);
\draw [->, >=Stealth] (3,13.25) -- (5,13.25);
\draw [->, >=Stealth] (7.25,13.25) -- (8.5,13.25);
\draw [->, >=Stealth] (13.5,13.25) -- (14.75,13.25);
\draw [->, >=Stealth] (17,13.25) -- (18.5,13.25);
\node [font=\footnotesize] at (6,14) {Step0};
\node [font=\footnotesize] at (9.5,14) {Step1};
\node [font=\footnotesize] at (15.75,14) {Step30};
\node [font=\footnotesize] at (6.5,11.75) {Unpacker};
\node [font=\footnotesize] at (12.5,8.75) {Poseidon Hash};
\draw [->, >=Stealth] (2.75,8.75) -- (10.5,8.75);
\draw [->, >=Stealth] (15,8.75) -- (18.5,8.75);
\draw  (12.5,14) circle (0.15 cm);
\draw  (11.5,14) circle (0.15 cm);
\draw  (13.5,14) circle (0.15 cm);
\node [font=\footnotesize] at (19.75,8.75) {Hash out};
\node [font=\footnotesize] at (1.75,8.75) {Hash in};
\node [font=\footnotesize] at (1.75,14.75) {StateA in};
\node [font=\footnotesize] at (1.75,13.25) {StateB in};
\node [font=\footnotesize] at (20,14.75) {StateA out};
\node [font=\footnotesize] at (20,13.25) {StateB out};
\end{circuitikz}

\caption{Conceptual view of the unpacking circuit}
\label{fig:my_label}
\end{figure}

The second DFA detects the start and end of comments (both one line and multiline), single and
double quote strings, and regular expressions. The DFA influences the transition of the keyword
DFA. In particular, if the keyword DFA has encountered a prefix of a keyword that is followed by
a symbol that indicates the start of a substring that may be recognized by the second DFA
then the keyword DFA returns to its start state. If the second DFA recognizes that lexical
analysis places the current character inside a comment or quoted string, then the keyword DFA
remains in the start state. 

\subsection{Increasing Prover Efficiency: Packing and Batching}
We use two optimizations to speed up the processing of the input file: packing and batching.

\paragraph{Packing}
In order to reduce the number of iterations of the Nova loop, and to quickly compute the Poseidon Hash of the input file, the prover compacts multiple input characters into a single packed input, similar to the idea in [8]. The only native type in Circom is the field element. A signal in Circom represents a field element. They can be used as inputs, outputs, or intermediate values within the circuit. Signals can be declared with specific bit lengths, but they ultimately represent elements of the underlying field.

In our implementation, we use the Vesta prime field, which has a prime number close to $2^{252}$. This choice is motivated by the fact that Vesta is one of the elliptic curves supported by Nova for efficient proof generation and verification. Hence, in our circuits, all datatypes have a uniform size of 252 bits. Using an input signal for each character would be wasteful since the character occupies only 8 bits (the prover treats input files as byte streams and does not treat Unicode characters as a unit entity). The Rust driver program packs 31 characters into a single element (since $31 \times 8 = 248$ bits, which fits within the 252-bit field element). The packed input is then provided to the Circom circuit as a single input signal. An unpack circuit component assumes that 31 bytes have been packed into an input signal. It then unpacks them and daisy chains 31 DFA step function circuits with the output state of one circuit being fed as the input state of the next one (Figure \ref{fig:my_label}). Thus, this enhancement produces a 31-fold speedup in the computation of the hash. Circom reports that if a circuit computes 31 steps of the DFA and computes one stage of the Poseidon hash, then it needs 11,710 non-linear constraints. Since each step of the DFA needs about 362 constraints, the Poseidon hash itself needs fewer than 500 non-linear constraints.

\paragraph{Batching}
Each iteration in Nova comes with a considerable amount of overhead. Packed inputs are batched in groups of $N$. That is, $31N$ bytes are processed in each iteration of the Nova circuit. Large batch sizes reduce the number of Nova iterations and hence the time taken to create a Nova proof. However, three costs are associated with the increase in circuit size:

\begin{enumerate}
    \item The Circom compiler takes proportionally more time and memory to produce a R1CS translation of the Circom circuit, and to create the witness generator. This is  a one-time cost that is paid whenever a browser extension is distributed.
    \item The time to create public parameters increases. This cost is paid once whenever a browser extension is distributed.
    \item The time to verify a proof increases. This cost is paid once for each installation of the browser extension. As can be seen in the Experimental Results Section, this is usually less than one second for each installed extension.
\end{enumerate}

We experimentally determined a good batch size to be $N=100$. This batch size offers a good trade-off between the prover time and the other costs mentioned above. When the input file is large, the prover time dominates the time taken for the steps.

\section{Experimental Results}
In order to assess the feasibility of using the Nova-based prover, we executed Safexten using multiple real-world JavaScript chrome extensions sources on a consumer grade laptop. The specifications for the laptop are: Intel Core i7 13700H (1.8GHz) Processor, 16GB DDR5 RAM, NVIDIA GeForce RTX 4060 Graphics Card and Ubuntu 22.04.03 running under WSL 2.

The code for the Nova Scotia middleware was significantly rewritten in order to avoid the repeated spawning of witness-generation processes. Instead, our implementation uses Rust's Foreign Function Interface to directly call the C++ code produced by the Circom compiler. The executables were compiled with the CUDA option enabled to utilize the GPU. 

\begin{table}
\centering

\begin{tabular}{|l|l|l|l|l|}
\hline
Keyword Length & R1CS Size& Running time& Public Param& Proof Verification\\
(chars) & (MB) & (s) & Time (s) & Time (ms)\\
\hline
5 & 108.7387358 & 289.72 & 10.56 & 429.92 \\
10 & 125.7108154 & 323.22 & 11.13 & 492.76 \\
15 & 143.7447968 & 357.37 & 11.24 & 523.23 \\
20 & 161.7787781 & 386.89 & 19.19 & 579.24 \\
25 & 179.8127594 & 415.92 & 20.25 & 624.75 \\
\hline
\end{tabular}
\label{tab:exper-time-inc-length}
\caption{Running-time as function of increasing keyword length (single keyword). Input JavaScript file size is 1.4 MB. Each iteration of Nova processes 3100 characters of the input file. The last iteration of Nova is padded with NUL characters to achieve the length of 3100.
The browser extension JavaScript file size is 1.4 MB.}
\end{table}

\begin{figure}
    \centering
    \includegraphics[width=0.75\linewidth]{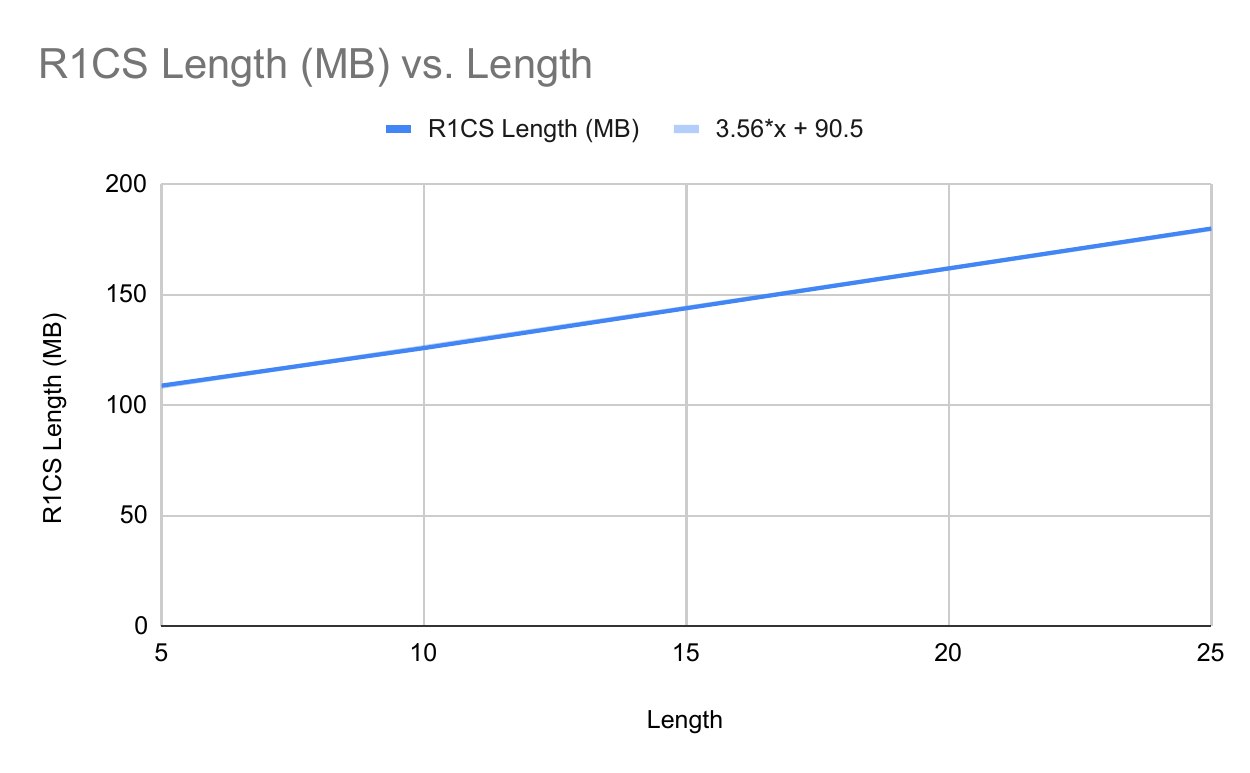}
    \caption{Increase in size of R1CS file generated by Circom as a function of keyword length.}
    \label{fig:r1cs-size-vs-length}
\end{figure}

\begin{figure}
    \centering
    \includegraphics[width=0.75\linewidth]{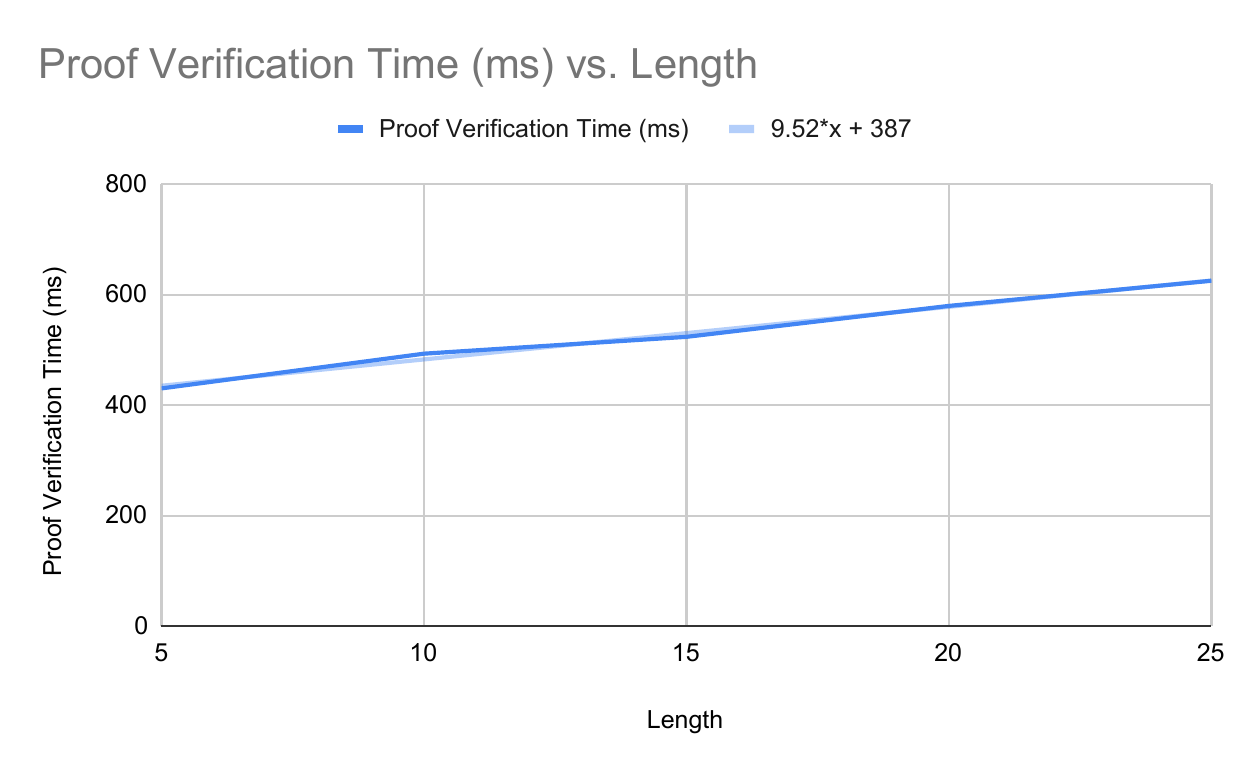}
    \caption{Proof verification time as a function of keyword length}
    \label{fig:snark-time-vs-length}
\end{figure}

We first ran experiments to check the sensitivity of the prover and the verifier to increasingly long keywords, As can be seen in Table \ref{tab:exper-time-inc-length}, most outcomes increase linearly with the size of the keyword. The increase in the size of the keyword by one character represents only a small increase in the underlying DFA: one additional state and a few additional transitions. Since the DFA is effectively replicated 3100 times in the Circom circuit, this results in a large increase in the size of the generated R1CS file. Each additional character contributes to a 3.56 MB increase in the file size (Figure \ref{fig:r1cs-size-vs-length}). The time to compute the public parameters increases as a function of the R1CS file size, but it is not quite linear. Our assumption is that public parameters will be either bundled with the browser or will be downloaded before extensions are verified for safety. The verification time for the proofs is a linear function of the circuit size (Figure \ref{fig:snark-time-vs-length}). As can be seen, the verification time is less than one second, even for large keywords. For a five-keyword DFA, the verification time is, on average, 526 ms, for files between 12KB and 120KB in length.

\begin{table}
\centering

\begin{tabular}{|l|l|l|l|l|}
\hline
Number& R1CS Size& Running time& Public Param& Proof Verification\\
keywords &(MB) & (s) &Time (s) & Time (ms) \\
\hline
1 & 113.6 & 375.84 & 16.42 & 764.86 \\
2 & 150.5 & 481.51 & 17.22 & 856.55 \\
3 & 187.1 & 482.79 & 29.54 & 805.59 \\
4 & 194.4 & 500.37 & 32.86 & 878.6 \\
5 & 207.0 & 527.37 & 31.42 & 950.67 \\
\hline
\end{tabular}
\caption{Running time as a function of the number of keywords processed by DFA. The keywords used are: fetch, eval, executeScript, localStorage, referrer. The browser extension JavaScript file size is 1.4 MB.}
\label{tab:runtime}
\end{table}

\begin{table}
    \centering
    \begin{tabular}{|c|c|c|}
    \hline
    Circuit Configuration & Public Parameter & Running \\
                          & Time (s) & Time (s)\\
    \hline
     Without hash    & 20.43 & 37.20\\
     \hline
     With hash    & 20.88 & 39.18\\
         \hline
    \end{tabular}
    \caption{Time to compute the proof without and with the Poseidon Hash component. Input file size is 120 KB. Circuit encodes for five keywords.
    The overhead for hash computation amounts to 5.3\%.}
    \label{tab:hashtime}
\end{table}

Table \ref{tab:runtime} shows the variation of the running time as a function of the number of keywords recognized by the DFA. Although our prover has been tested for up to five keywords, the time taken scales linearly with the number of keywords. Each additional keyword only adds about 25 seconds to the proof generation time. Notably, as the number of keywords increases, the time to generate public parameters increases.

Table \ref{tab:hashtime} shows that the computation of the Poseidon hash adds only a small overhead to the computation of the proof.






%
%
%
\bibliographystyle{splncs04}
\bibliography{mybibliography}
%




\end{document}